\documentclass[conference]{IEEEtran}
\IEEEoverridecommandlockouts

\usepackage{cite}
\usepackage{amsmath,amssymb,amsfonts}
\usepackage{graphicx}
\usepackage{textcomp}
\usepackage{xcolor}
\usepackage{booktabs}
\usepackage{enumitem}
\usepackage{url}
\usepackage{eso-pic}

\def\BibTeX{{\rm B\kern-.05em{\sc i\kern-.025em b}\kern-.08em
    T\kern-.1667em\lower.7ex\hbox{E}\kern-.125emX}}
\newcommand{\pmci}[1]{{\tiny\,\(\pm\) #1}}

\begin{document}

\title{EmoPilot: Label-Free Emotion Cue Prediction for Zero-Shot Text-to-Speech}

% Public author block for the SLT 2026 camera-ready version.
% ORCID iDs (author order):
% Yiyang Chen: 0009-0009-6260-4161
% Tianze Xu: 0009-0009-9207-4149
% Aref Farhadipour: 0000-0002-3447-4330
% Sergio Burdisso: 0000-0002-7694-6834
% Pawel Cyrta: 0000-0003-4981-3670
% Volker Dellwo: 0000-0002-8494-6025
% Srikanth Madikeri: 0009-0000-9752-1619
% Ricard Marxer: 0000-0001-5099-5059
% Petr Motlicek: 0000-0001-6467-1119
\author{
\IEEEauthorblockN{
\textit{Yiyang Chen}\textsuperscript{1}, \textit{Tianze Xu}\textsuperscript{1},
\textit{Aref Farhadipour}\textsuperscript{1}, \textit{Sergio Burdisso}\textsuperscript{2},\\
\textit{Pawel Cyrta}\textsuperscript{3}, \textit{Volker Dellwo}\textsuperscript{1},
\textit{Srikanth Madikeri}\textsuperscript{1}, \textit{Ricard Marxer}\textsuperscript{4},
\textit{Petr Motlicek}\textsuperscript{1}}
\IEEEauthorblockA{
\textsuperscript{1}University of Zurich, Switzerland\quad
\textsuperscript{2}Idiap Research Institute, Switzerland\\
\textsuperscript{3}Stenograf, Poland\quad
\textsuperscript{4}CNRS, ILLS \& LIS, Universit\'e de Toulon, France}
\thanks{Part of this work was carried out during the JSALT 2025 workshop as part of the Play-your-Part team. The workshop was supported by discretionary funds from Johns Hopkins University and by the Ministry of Education, Youth and Sports of the Czech Republic through the OP JAK project ``Linguistics, Artificial Intelligence and Language and Speech Technologies: From Research to Applications'' (project ID CZ.02.01.01/00/23 020/0008518). This work received funding from the French National Research Agency through grant ANR-20-CE23-0012-01 MIM. The authors thank Yannick Estève and Aran Emînî for helpful discussions on text-to-speech synthesis, and Markus Müller for useful feedback.}}

% First-page IEEE notice for the accepted manuscript deposited on arXiv.
\AddToShipoutPictureFG*{%
  \AtPageLowerLeft{%
    \put(54,22){%
      \parbox[b]{504pt}{\fontsize{7}{8}\selectfont
        \copyright{} 2026 IEEE. Personal use of this material is permitted. Permission from IEEE must be obtained for all other uses, in any current or future media, including reprinting/republishing this material for advertising or promotional purposes, creating new collective works, for resale or redistribution to servers or lists, or reuse of any copyrighted component of this work in other works.
      }%
    }%
  }%
}

\maketitle

\begin{abstract}

Modern zero-shot text-to-speech (TTS) systems can clone a speaker from a short reference prompt.
Yet expressive emotional control still relies on a suitable emotion prompt manually provided by the user, which is labor-intensive for long-form generation where each sentence may require a different emotional delivery.
Existing automatic attempts reduce manual prompting by mapping text to symbolic emotion labels; however,
this label-based abstraction can collapse subtly different emotional deliveries into the same category.
We propose \emph{EmoPilot}, a family of label-free systems that predict TTS backend emotion embeddings from target text alone or together with a speaker prompt. The predictors learn from paired audio embeddings without explicit emotion-category or Valence-Arousal-Dominance (VAD) annotation targets. The predicted embeddings support audio-prompt retrieval or direct latent conditioning.
On MSP-Podcast with IndexTTS2, our best label-free retrieval system achieves 0.81 prompt-level
cosine similarity (Prompt-CoS) and 3.42 generation mean opinion score (G-MOS),
approaching the 3.67 G-MOS upper bound obtained with the ground-truth emotion prompt. Label-free prediction thus offers scalable emotional expressiveness for long-form TTS.
\end{abstract}


\section{Introduction}

Zero-shot text-to-speech (TTS) systems have made rapid progress in generating natural and expressive speech~\cite{casanova2024xtts,chen2025f5tts,du2025cosyvoice3,deng2025indextts,liao2024fishspeech,Qwen3-TTS}. 
These systems clone speaker timbre from an audio prompt, while affect is shaped by prompt cues, target text, and the backend's learned prosody prior. Retrieval-Augmented Generation TTS (RAG-TTS)~\cite{xue2024RAG} notes that speech prompts influence speaker style, prosody, and emotion, F5-TTS~\cite{chen2025f5tts} reports limited fine-grained control over emotion-related paralinguistic details, and CosyVoice3~\cite{du2025cosyvoice3} shows weaker emotion accuracy when target text is unrelated to the desired emotion. 

The observations above motivate TTS systems that expose emotion as a separate input to the synthesizer. Existing emotion-control TTS systems provide this input through acoustic prompts~\cite{zhou2025indextts2}, discrete emotion categories and Valence-Arousal-Dominance (VAD) values~\cite{li2026emorltts,wu2024laughlater,zhou2024padcontrol,cho2024emospherepp,liang2025ecetts}, or natural language descriptions~\cite{yang2025emovoice,chen2024emoknob,cheng2025umetts}, to guide emotional expression.
A suitable emotion prompt can strengthen emotional expression in an individual sentence. However, manually selecting such a prompt for every utterance is inefficient and difficult to scale to long-form synthesis.

Recent work therefore maps text into symbolic affect controls to improve automation, such as categorical emotion states, pseudo-VAD values, paralinguistic attributes, word-level annotations, or segment-level emotion-duration prompts~\cite{cha2025jelly,liu2025uddetts,liu2025vadcodebook,jing2024paraevits,wang2025emofilm,liang2026tedtts}. 
These symbolic front ends reduce per-utterance manual selection, although their abstraction from text into labels or low-dimensional values may collapse subtly different affective realizations into similar conditions. 
To reduce reliance on label-based control, systems such as XEmoRAG retrieve emotional audio with controllable emotion levels through a task-specific retrieval pipeline~\cite{xemorag}. 
Broader retrieval work, however, usually focuses on generic style or context matching~\cite{xue2024RAG,luo2025autostyletts}, rather than label-free text-to-emotion cue prediction for a TTS emotion interface.

Table~\ref{tab:related_taxonomy} summarizes this progression across representative prior work.
Here, \emph{Auto} means no per-utterance manual cue selection, and \emph{Exposed} means that the emotion cue can be inspected or replaced prior to inference.

\begin{table}[t]
\centering
\caption{Comparison of front-end emotion-conditioning properties.
Every prior approach fails at least one criterion;
EmoPilot satisfies all four simultaneously.}
\label{tab:related_taxonomy}
\fontsize{7.5pt}{9pt}\selectfont
\setlength{\tabcolsep}{4pt}
\renewcommand{\arraystretch}{1.05}
\begin{tabular}{lcccc}
\toprule
Setting & Auto & Exposed & Label-free & Backend cue \\
\midrule
Speaker-only TTS & \(\checkmark\) & \(\times\) & \(\times\) & \(\times\) \\
Emotion-control TTS & \(\times\) & \(\checkmark\) & \(\times\) & \(\checkmark\) \\
Automatic symbolic front end & \(\checkmark\) & \(\checkmark\) & \(\times\) & \(\checkmark\) \\
\midrule
\textbf{EmoPilot} & \(\checkmark\) & \(\checkmark\) & \(\checkmark\) & \(\checkmark\) \\
\bottomrule
\end{tabular}
\end{table}

Table~\ref{tab:related_taxonomy} shows that expressive TTS still lacks label-free text-to-emotion cue prediction whose output can be directly used by the TTS backend. To bridge this gap, we propose \emph{EmoPilot}, a label-free emotion cue prediction framework for zero-shot TTS. EmoPilot predicts a target-side representation directly in the TTS emotion-embedding space from target text, optionally with the required speaker prompt. The prediction is used either to retrieve an audio prompt \(X^\star\) from an emotion bank or to provide a direct latent cue \(\hat{\mathbf{e}}_B\) for compatible backends. 

Our main contributions are:
(i)~\emph{EmoPilot}, a label-free framework that predicts emotion cues directly in the TTS backend
embedding space, requiring no explicit emotion-category or VAD-annotation labels;
(ii)~two inference modes --- retrieval and direct latent conditioning --- and two predictor
architectures --- a text-only FFN and a text-plus-speaker Transformer --- yielding three
complementary systems;
(iii)~systematic benchmarking against explicit VAD-conditioned baselines on MSP-Podcast
with IndexTTS2, showing that label-free retrieval approaches oracle prompt performance
while outperforming symbolic VAD routing.

\begin{figure*}[t]
    \centering
    \includegraphics[width=\textwidth]{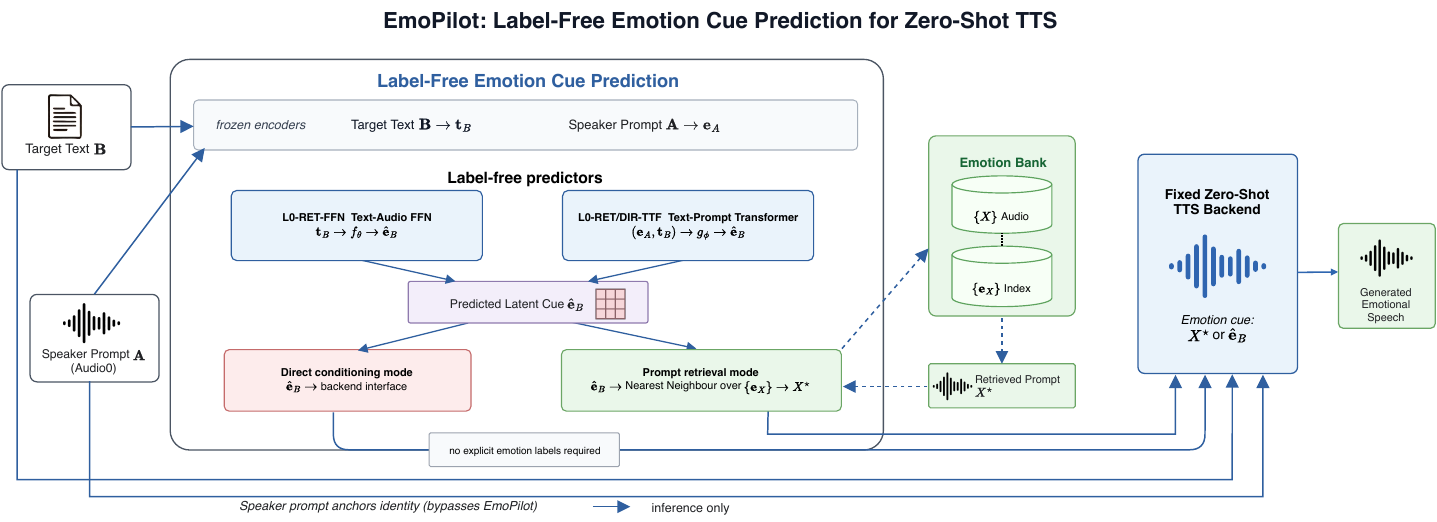}
    \caption{
    Inference overview of EmoPilot. Given target text \(\mathbf{B}\) and 
    speaker prompt \(\mathbf{A}\), EmoPilot predicts a target-side emotion cue 
    \(\hat{\mathbf{e}}_B\), which is used either to retrieve prompt 
    \(X^\star\) or to provide direct latent conditioning; \(\mathbf{A}\) also provides speaker conditioning directly to the backend.
    }
    \label{fig:overview}
\end{figure*}

% ---------------- Method ----------------
\section{Method}
\label{sec:method}

% \subsection{Problem Setup and Notation}

%
EmoPilot is a front-end module that runs prior to TTS inference.
Given target text \(\mathbf{B}\), a required speaker prompt \(\mathbf{A}\) that fixes the target speaker identity,
and a bank of candidate utterances \(\mathcal{P}\) from which an audio emotion prompt may be retrieved,
the goal is to predict a target-side emotion cue \(\hat{\mathbf{e}}_B\) in the TTS emotion-embedding space
(hat denotes a predicted quantity throughout, as opposed to ground-truth values)
that guides a fixed zero-shot TTS backend while preserving the speaker identity carried by \(\mathbf{A}\).
In practice, a zero-shot TTS backend may expose only an audio-prompt interface, or it may additionally expose a latent emotion interface.
This gives rise to two possible scenarios that we term retrieval mode and direct conditioning mode.
In retrieval mode (RET), \(\hat{\mathbf{e}}_B\) queries \(\mathcal{P}\) to select the closest real audio prompt \(X^\star\),
which works with any audio-prompt-capable backend and keeps the cue human-auditable.
In direct conditioning mode (DIR), \(\hat{\mathbf{e}}_B\) is injected into the backend's latent emotion interface,
bypassing the pool-coverage constraint of retrieval.

We use IndexTTS2 as the synthesis backend.
IndexTTS2's emotion encoder maps audio to fixed-length emotion embedding vectors:
\[
\mathbf{e}_A = \mathrm{Enc}_{\mathrm{emo}}(\mathbf{A}), \qquad
\mathbf{e}_X = \mathrm{Enc}_{\mathrm{emo}}(X),
\]
where \(X \in \mathcal{P}\) denotes a generic candidate utterance. Here, \(\mathbf{A}\) is the required speaker prompt already provided to the zero-shot TTS backend; \(\mathbf{e}_A\) is derived from that same prompt and does not introduce an additional emotion prompt.
The emotion cue predictor is trained to approximate \(\mathbf{e}^{\mathrm{gt}}_B\),
the ground-truth emotion embedding extracted from \(\mathbf{Y}_B^{\mathrm{gt}}\), the audio recording of text \(\mathbf{B}\) available at training time:

\[
\mathbf{e}^{\mathrm{gt}}_B = Enc_{emo}(\mathbf{Y}_B^{\mathrm{gt}}).
\]
The target text is encoded by a frozen Qwen3 text encoder and mean-pooled to a fixed-length vector:
\[
\mathbf{t}_B = \mathrm{pool}(\mathrm{Enc}_{\mathrm{text}}(\mathbf{B})).
\]
Throughout the paper, cosine similarity is defined as
\[
\operatorname{sim}_{\cos}(\mathbf{u},\mathbf{w})
=
\frac{\mathbf{u}^{\top}\mathbf{w}}
{\|\mathbf{u}\|_2\|\mathbf{w}\|_2}.
\]

Our label-free (L0) systems learn to predict \(\hat{\mathbf{e}}_B\) directly in the TTS emotion-embedding space,
without explicit emotion labels or VAD annotations as prediction targets or inference inputs.
Since VAD-based symbolic prediction represents the dominant prior approach,
we also include explicit VAD-conditioned baselines to test whether routing through
a low-dimensional symbolic representation limits emotion cue quality.
For these VAD-based baselines, \(\mathbf{v}_B\) denotes the target VAD vector,
\(\hat{\mathbf{v}}^{\mathrm{text}}_B\) denotes a text-predicted VAD vector,
and \(\mathbf{v}_X\) denotes the VAD vector associated with a candidate \(X\).
Table~\ref{tab:variant_summary} summarises all systems;
the following subsections describe each predictor in turn.

\begin{table*}[t]
\centering
\caption{%
Summary of all EmoPilot cue-prediction systems.
Each system ID encodes three properties separated by hyphens:
approach (L0: label-free; VAD: explicit Valence-Arousal-Dominance),
inference mode (RET: retrieval --- the predicted cue \(\hat{\mathbf{e}}_B\) selects a real audio prompt \(X^\star\);
DIR: direct conditioning --- \(\hat{\mathbf{e}}_B\) is injected into the backend latent interface),
and predictor family (FFN: feed-forward network; TTF: Text-Prompt Transformer;
VTF: VAD-Prompt Transformer; LLM: pretrained large language model used without fine-tuning
\emph{Input at inference} lists only features available without oracle information;
\emph{Supervision / loss} gives the training objective;
\emph{Cue application} describes how the predicted cue is used at test time.}
\label{tab:variant_summary}
\small
\setlength{\tabcolsep}{4pt}
\begin{tabular}{l|l|l|l|l}
\toprule
ID & Predictor & Input at inference & Supervision / loss & Cue application \\
\midrule
\multicolumn{5}{c}{\emph{Explicit VAD-conditioned baselines}} \\
\midrule
VAD-RET-LLM
& none
& \(\mathbf{B} \rightarrow \hat{\mathbf{v}}^{\mathrm{text}}_B\)
& none
& \(X^\star\) via nearest neighbor over \(\{\mathbf{v}_X\}\) \\
\midrule
VAD-RET-VTF
& VAD-Prompt Transformer \(h_\psi\)
& \((\mathbf{e}_A,\hat{\mathbf{v}}^{\mathrm{text}}_B)\)
& \(1-\operatorname{sim}_{\cos}(\hat{\mathbf{e}}_B,\mathbf{e}^{\mathrm{gt}}_B)\)
& \(X^\star\) via nearest neighbor over \(\{\mathbf{e}_X\}\) \\
\midrule
VAD-DIR-VTF
& VAD-Prompt Transformer \(h_\psi\)
& \((\mathbf{e}_A,\hat{\mathbf{v}}^{\mathrm{text}}_B)\)
& \(1-\operatorname{sim}_{\cos}(\hat{\mathbf{e}}_B,\mathbf{e}^{\mathrm{gt}}_B)\)
& direct \(\hat{\mathbf{e}}_B\) \\
\midrule
\multicolumn{5}{c}{\emph{Main label-free systems}} \\
\midrule
L0-RET-FFN 
& Text-Audio FFN \(f_\theta\)
& \(\mathbf{t}_B\)
& \(\mathcal{L}_{\mathrm{InfoNCE}}(\hat{\mathbf{e}}_B,\mathbf{e}^{\mathrm{gt}}_B)\)
& \(X^\star\) via nearest neighbor over \(\{\mathbf{e}_X\}\) \\
\midrule
L0-RET-TTF 
& Text-Prompt Transformer \(g_\phi\)
& \((\mathbf{e}_A,\mathbf{t}_B)\)
& \(1-\operatorname{sim}_{\cos}(\hat{\mathbf{e}}_B,\mathbf{e}^{\mathrm{gt}}_B)\)
& \(X^\star\) via nearest neighbor over \(\{\mathbf{e}_X\}\) \\
\midrule
L0-DIR-TTF 
& Text-Prompt Transformer \(g_\phi\)
& \((\mathbf{e}_A,\mathbf{t}_B)\)
& \(1-\operatorname{sim}_{\cos}(\hat{\mathbf{e}}_B,\mathbf{e}^{\mathrm{gt}}_B)\)
& direct \(\hat{\mathbf{e}}_B\) \\
\bottomrule
\end{tabular}
\end{table*}

\subsection{Label-Free (L0) Emotion Cue Prediction}

We propose two L0 predictors.
The first maps target text directly into audio emotion space via a feed-forward network.
The second additionally conditions on the speaker prompt using a Transformer,
and supports both retrieval and direct conditioning at inference.

\subsubsection{Retrieval via Learned Text-to-Audio Mapping}

L0-RET-FFN maps the target text embedding into the audio emotion-embedding space:
\[
\mathbf{t}_B = \mathrm{pool}(\mathrm{Enc}_{\mathrm{text}}(\mathbf{B})) \in \mathbb{R}^{d_t},
\qquad
\hat{\mathbf{e}}_B=f_\theta(\mathbf{t}_B)\in\mathbb{R}^{d_a}.
\]
In our implementation, \(\mathbf{t}_B\) is extracted by Qwen3-Embedding-0.6B~\cite{qwen3embedding}\footnote{\url{https://huggingface.co/Qwen/Qwen3-Embedding-0.6B}} with \(d_t=1024\), and \(\mathbf{e}^{\mathrm{gt}}_B\) is extracted by the frozen IndexTTS2 emotion encoder with \(d_a=1280\). The supervision target is the frozen IndexTTS2 emotion embedding itself, so the predicted embedding remains directly usable by the IndexTTS2 backend.

We optimize \(f_\theta\) with in-batch InfoNCE~\cite{oord2019InfoNCE}:
\[
\mathcal{L}_{\mathrm{InfoNCE}}
=
-\frac{1}{N}\sum_{i=1}^{N}
\log
\frac{
\exp\left(\operatorname{sim}_{\cos}(\hat{\mathbf{e}}_{B,i},\mathbf{e}^{\mathrm{gt}}_{B,i})/\tau\right)
}{
\sum_{j=1}^{N}
\exp\left(\operatorname{sim}_{\cos}(\hat{\mathbf{e}}_{B,i},\mathbf{e}^{\mathrm{gt}}_{B,j})/\tau\right)
}.
\]
Here, \(N\) is the mini-batch size and \(\tau\) is the temperature. At inference, the predicted embedding retrieves the nearest audio prompt:
\[
X^\star_{\mathrm{L0\text{-}RET\text{-}FFN}}
=
\arg\max_{X\in\mathcal{P}}
\operatorname{sim}_{\cos}(\hat{\mathbf{e}}_B,\mathbf{e}_X).
\]

\subsubsection{Retrieval and Direct Conditioning via Text-Prompt Transformer}

The Text-Prompt Transformer uses the target text embedding and the emotion embedding of the required speaker prompt:
\[
\hat{\mathbf{e}}_B
=
g_\phi(\mathbf{e}_A,\mathbf{t}_B).
\]
Because \(\mathbf{A}\) is the standard zero-shot speaker prompt, \(\mathbf{e}_A\) is available at fair inference. The model is trained with cosine alignment to the paired target audio embedding:
\[
\mathcal{L}_{\cos}
=
1-\operatorname{sim}_{\cos}(\hat{\mathbf{e}}_B,\mathbf{e}^{\mathrm{gt}}_B).
\]

This predictor supports two inference strategies. In L0-RET-TTF, \(\hat{\mathbf{e}}_B\) is used as a query to retrieve a real emotional prompt:
\[
X^\star_{\mathrm{L0\text{-}RET\text{-}TTF}}
=
\arg\max_{X\in\mathcal{P}}
\operatorname{sim}_{\cos}(\hat{\mathbf{e}}_B,\mathbf{e}_X).
\]
In L0-DIR-TTF, the same \(\hat{\mathbf{e}}_B\) is passed directly to a compatible backend emotion interface. This direct mode tests whether the predicted latent condition itself can guide acoustic synthesis without nearest-neighbor prompt retrieval.

% \paragraph{Implementation details.}
All label-free cue predictors use frozen Qwen3 and IndexTTS2 encoders. L0-RET-FFN is a two-layer FFN with hidden size 1024 and dropout 0.1, trained with in-batch InfoNCE using \(\tau=0.07\), batch size 256, AdamW with learning rate \(2\times10^{-4}\) and weight decay \(10^{-2}\), for up to 100 epochs with validation-cosine model selection. L0-RET-TTF and L0-DIR-TTF use a 4-layer Transformer encoder with \(d_{\mathrm{model}}=512\), 8 attention heads, dropout 0.1, batch size 512, and AdamW with learning rate \(10^{-4}\) and weight decay \(10^{-4}\) for 100 epochs. 

The FFN train/dev split excludes evaluation utterances and speakers and uses a speaker-grouped 20\% validation split. Transformer training uses within-speaker ordered pairs \((u,v)\), \(u\neq v\), with a 60/20/20 train/validation/test split (520,353 / 173,451 / 173,452 pairs). VAD annotations are used for data balancing, but not as prediction targets or inference inputs for L0 methods.

\subsection{Explicit VAD-Conditioned Baselines}
Three VAD-conditioned baselines test whether low-dimensional VAD control suffices for emotion cue prediction in our setting.

\subsubsection{VAD-RET-LLM}

VAD-RET-LLM has no trainable module. For each target text \(\mathbf{B}\), we prompt Claude 3.5 Sonnet\footnote{\url{https://console.anthropic.com/dashboard}} with a fixed \(3\times7\) in-context prompt, containing one MSP-Podcast utterance for each ordinal level 1--7 in each VAD dimension. The LLM predicts a text-derived VAD vector:
\[
\hat{\mathbf{v}}^{\mathrm{text}}_B\in\mathbb{R}^3.
\]
Retrieval is performed by nearest-neighbor search over candidate VAD vectors \(\{\mathbf{v}_X\}\). We use a diagonal Mahalanobis score~\cite{mahalanobis1936generalized}:
\[
\mathrm{score}_{\mathrm{vad}}(\mathbf{B},X)
=
-
(\hat{\mathbf{v}}^{\mathrm{text}}_B-\mathbf{v}_X)^\top
\Sigma^{-1}
(\hat{\mathbf{v}}^{\mathrm{text}}_B-\mathbf{v}_X),
\]
where \(\Sigma\) is estimated on the development set. The retrieved prompt is
\[
X^\star_{\mathrm{VAD\text{-}RET\text{-}LLM}}
=
\arg\max_{X\in\mathcal{P}}
\mathrm{score}_{\mathrm{vad}}(\mathbf{B},X).
\]

\subsubsection{VAD-RET-VTF and VAD-DIR-VTF}

To select the architecture for this mapping, we compare identity, linear, MLP, and Transformer variants for \((\mathbf{e}_A,\mathbf{v}_B)\mapsto\hat{\mathbf{e}}_B\). As shown in Table~\ref{tab:vad_prompt}, the Transformer achieves the highest cosine alignment across the tested architectures, so both VTF systems use it as \(h_\psi\).

VAD-RET-VTF and VAD-DIR-VTF share the VAD-Prompt Transformer \(h_\psi(\mathbf{e}_A, \mathbf{v}_B)\).
During training, \(\mathbf{v}_B\) is the target VAD vector and the model is optimised with cosine alignment to \(\mathbf{e}^{\mathrm{gt}}_B\).
At fair inference, \(\mathbf{v}_B\) is replaced by the LLM-predicted \(\hat{\mathbf{v}}^{\mathrm{text}}_B\);
GT-VAD is reserved for oracle diagnostics only.
VAD-RET-VTF uses \(\hat{\mathbf{e}}_B\) to retrieve the nearest candidate from \(\mathcal{P}\);
VAD-DIR-VTF passes \(\hat{\mathbf{e}}_B\) directly to the backend emotion interface.

\begin{table}[t]
\centering
\caption{VAD-prompt embedding mapping results.}
\label{tab:vad_prompt}
\small
\begin{tabular}{l|c|c}
\toprule
Model & Test cosine similarity \(\uparrow\) & Similarity Loss \(\downarrow\) \\
\midrule
Identity & 0.6506 & -- \\
Linear & 0.7691 & 0.231 \\
MLP & 0.8783 & 0.116 \\
Transformer & \textbf{0.8887} & \textbf{0.085} \\
\bottomrule
\end{tabular}
\end{table}

\subsection{Emotion Bank and Backend Conditioning}

The emotion bank \(\mathcal{P}\) contains candidate utterances \(X\). For each candidate, we precompute its IndexTTS2 emotion embedding \(\mathbf{e}_X\); for VAD baselines, we also store or estimate its VAD vector \(\mathbf{v}_X\). All RET methods return a top-1 audio prompt \(X^\star\), which is used as the emotion prompt for the fixed TTS backend. All DIR methods instead pass \(\hat{\mathbf{e}}_B\) directly to a compatible backend emotion interface.

\subsection{Auxiliary Embedding-to-VAD Probe}

When candidate-side VAD values are needed for VAD baselines and native VAD labels are unavailable, we use an auxiliary embedding-to-VAD probe. The probe is trained on MSP-Podcast utterances with official VAD annotations. For each utterance \(u\), we extract its frozen IndexTTS2 emotion embedding \(\mathbf{e}_u\)
and discretize the Valence, Arousal, and Dominance scores into seven ordinal bins \(1\)--\(7\).
Given \(\mathbf{e}_u\), the probe predicts the three VAD-bin distributions:
\[
\hat{\mathbf{z}} = p_\omega(\mathbf{e}_u),
\]
where \(p_\omega\) is a lightweight MLP classifier with a shared two-layer backbone and three classification heads. The probe is trained with cross-entropy over the three VAD dimensions:
\[
\mathcal{L}_{\mathrm{VAD}}
=
\mathcal{L}_{V}
+
\mathcal{L}_{A}
+
\mathcal{L}_{D}.
\]
Training uses a speaker-disjoint 8:1:1 train/validation/test split; the same split is used for the emotion2vec+ (large) comparison reported in Table~\ref{tab:vad_probe}.

\section{Experiments}

\subsection{Data and Speaker-Disjoint Retrieval Pool}
\label{ssec:data_pool}
We evaluate on a balanced 96-utterance MSP-Podcast~\cite{busso2025msp} test set.
Each query contains a speaker prompt $\mathbf{A}$, target text, and a paired target waveform used only for supervision or evaluation.
Upper-bound rows use target-side information; fair rows use only target text, the speaker prompt, and predicted or retrieved cues.
The test utterances are balanced across 27 coarse VAD buckets after filtering for valid speaker ID, minimum duration, and usable transcripts.
The retrieval pool is speaker-disjoint from the test set: after removing the test files and all speakers appearing in the test set, it contains 148,911 utterances.
All retrieval methods use this same pool.

\subsection{Compared Systems}
\label{ssec:compared_systems}
We separately report prompt-level and generation-level evaluations.
Prompt-level evaluation measures the retrieved audio prompt \(X^\star\), while generation-level evaluation measures the synthesized waveform \(\hat{\mathbf{Y}}_B\).

The speaker-only and random baselines, explicit VAD baselines, and main label-free systems all use target text and speaker conditioning derived from $\mathbf{A}$. Retrieval methods use audio prompts selected from the shared pool, direct-conditioning methods use predicted emotion embeddings, and VAD-based methods use LLM-predicted VAD.
VAD labels of MSP-Podcast audio paired with the target text are treated as oracle-style material.
%The cross-system EmoSphere++ row remains outside the main tables because its public inference pipeline requires target-audio duration, which is unavailable under our fair input condition.
We report EmoSphere++ with LLM-VAD as a cross-system diagnostic in Table~\ref{tab:generation_obj}. Our adapter uses the mel spectrogram and frame count of $\mathbf{A}$ with approximate uniform frame-to-phoneme alignment for the target text, without paired target-audio duration or alignment.

Oracle rows include GT-VAD nearest retrieval, GT-VAD transformer retrieval or direct conditioning, and an IndexTTS2 upper bound that supplies the paired target GT waveform as the emotion prompt.

\subsection{Objective Metrics}
We report emotion similarity at two levels: selected-cue similarity prior to inference and generated-speech similarity after synthesis. Objective similarity scores are reported as mean \(\pm\) standard deviation over utterances.

\begin{itemize}

    \item \textbf{Prompt-level Cosine Similarity (Prompt-CoS)}: cosine similarity between the retrieved prompt embedding \(\mathbf{e}_{X^\star}\) and the ground-truth target embedding \(\mathbf{e}^{\mathrm{gt}}_B\), measured before synthesis.
    Reported only for RET systems.

    \item \textbf{Generated-speech Cosine Similarity (Gen-CoS)}: cosine similarity between the emotion embedding of the generated waveform \(\hat{\mathbf{Y}}_B\) and \(\mathbf{e}^{\mathrm{gt}}_B\), measured after synthesis using the frozen IndexTTS2 emotion encoder.

    \item \textbf{Speaker Similarity (SS)}: cosine similarity between L2-normalized WavLM-Base-Plus-SV speaker embeddings from generated speech and prompt \(\mathbf{A}\), with audio resampled to 16~kHz~\cite{chen2022wavlm}\footnote{\url{https://huggingface.co/microsoft/wavlm-base-plus-sv}}.

    \item \textbf{WER}: transcript preservation after synthesis, measured using Whisper Large-v2~\cite{radford2023robust}\footnote{\url{https://huggingface.co/openai/whisper-large-v2}}.
\end{itemize}

\subsection{Subjective Evaluation Protocol}
For subjective evaluation, listeners rate emotional match to the paired GT audio on a 1--5 mean-opinion-score (MOS) scale.
\textbf{Retrieval MOS (R-MOS)} is used for retrieved prompts, and \textbf{Generation MOS (G-MOS)} is used for generated speech.
The listening subset contains five target examples, presented in the audio gallery as \emph{happy}, \emph{angry}, \emph{sad}, \emph{frustrated}, and \emph{neutral}\footnote{\url{https://emopilot-demo.pages.dev/}}. The \emph{frustrated} example has the MSP-Podcast consensus label \emph{angry}.
We recruited 20 paid Prolific listeners who were native English speakers aged 18--60.
Listeners used a laptop  with headphones in a quiet environment.
Each listener rated 80 candidates, resulting in 1600 analyzed ratings; each system condition received 100 ratings (20 listeners $\times$ five target examples).
The target-example order and candidate order within each task were randomized per participant, and the interface required headphone/quiet-environment confirmation and minimum listening before scoring
\footnote{\url{https://emopilot-mos-eval.pages.dev/}}.

\section{Results}
\subsection{Embedding-Space Diagnostics}
\label{sec:embedding_diagnostics}
Before evaluating EmoPilot systems, we first examine whether the frozen IndexTTS2 emotion-embedding space contains recoverable affective information.
Table~\ref{tab:vad_probe} reports VAD-bin prediction results from the auxiliary embedding-to-VAD probe.
The probe achieves higher VAD prediction accuracy on IndexTTS2 emotion embeddings than on the emotion2vec+ (large) baseline~\cite{ma2024emotion2vec}, indicating that the IndexTTS2 space preserves more recoverable affective structure for our retrieval task.
This supports using cosine similarity in the IndexTTS2 emotion-embedding space as a practical objective proxy for emotional proximity.

\begin{table}[t]
\centering
\caption{Embedding-to-VAD probing performance (higher is better).}
\label{tab:vad_probe}
\small
\setlength{\tabcolsep}{4pt}
\begin{tabular}{l|ccc|c}
\toprule
Embedding Space & Val & Act & Dom & $\pm1$ \\
\midrule
emotion2vec+ (large) & 0.48 & 0.45 & 0.53 & 0.945 \\
IndexTTS2 & \textbf{0.820} & \textbf{0.846} & \textbf{0.845} & \textbf{0.970} \\
\bottomrule
\end{tabular}
\end{table}

We also test whether the embedding space is dominated by speaker identity.
Table~\ref{tab:speaker_probe} shows that the residual speaker signal is small, which helps rule out speaker-identity bias as the main factor in audio-prompt retrieval.

\begin{table}[t]
\centering
\caption{Auxiliary content probes for emotion embeddings.}
\label{tab:speaker_probe}
\small
\setlength{\tabcolsep}{4pt}
\resizebox{\columnwidth}{!}{%
\begin{tabular}{l|l|c}
\toprule
Probe & Target & Result \\
\midrule
Affective content & VAD within $\pm1$ bin & 94.5\%--97.0\% \\
Speaker content & Speaker-ID top-1 accuracy & 0.38\% (0.05\% chance) \\
\bottomrule
\end{tabular}
}
\end{table}

\subsection{Prompt-Level Objective Evaluation}
Table~\ref{tab:prompt_obj} reports Prompt-CoS for retrieved audio prompts. GT-VAD rows are oracle diagnostics using target-side affect annotations unavailable under fair inputs.

\begin{table}[t]
\centering
\caption{Prompt-level objective evaluation for retrieval-mode systems. Prompt-CoS is computed between the retrieved prompt embedding \(\mathbf{e}_{X^\star}\) and the paired target audio embedding \(\mathbf{e}^{\mathrm{gt}}_B\). Across evaluation tables, bold marks the best fair-input result per column; oracles are excluded.}
\label{tab:prompt_obj}
\fontsize{7.5pt}{9pt}\selectfont
\setlength{\tabcolsep}{2.5pt}
\resizebox{\columnwidth}{!}{%
\begin{tabular}{l|l|c}
\toprule
Method & Prompt source / retrieval rule & Prompt-CoS$\uparrow$ \\
\midrule
\multicolumn{3}{c}{\emph{Random baseline}} \\
\midrule
Random Prompt 
& random seed-42 prompt 
& 0.39 $\pm$ 0.14 \\
\midrule
\multicolumn{3}{c}{\emph{Explicit VAD RET baselines}} \\
\midrule
VAD-RET-LLM 
& \(X^\star\) via \(\hat{\mathbf{v}}^{\mathrm{text}}_B\) nearest VAD 
& 0.40 $\pm$ 0.14 \\
VAD-RET-VTF 
& \(X^\star\) via \((\mathbf{e}_A,\hat{\mathbf{v}}^{\mathrm{text}}_B)\rightarrow h_\psi \rightarrow \hat{\mathbf{e}}_B\) 
& 0.66 $\pm$ 0.17 \\
\midrule
\multicolumn{3}{c}{\emph{Main label-free RET systems}} \\
\midrule
L0-RET-FFN 
& \(X^\star\) via \(\mathbf{t}_B \rightarrow f_\theta \rightarrow \hat{\mathbf{e}}_B\) 
& 0.45 $\pm$ 0.11 \\
L0-RET-TTF 
& \(X^\star\) via \((\mathbf{e}_A,\mathbf{t}_B)\rightarrow g_\phi \rightarrow \hat{\mathbf{e}}_B\) 
& \textbf{0.81 $\pm$ 0.14} \\
\midrule
\multicolumn{3}{c}{\emph{Oracle diagnostics}} \\
\midrule
VAD-RET-LLM (GT-VAD) 
& GT-VAD nearest prompt 
& 0.45 $\pm$ 0.13 \\
VAD-RET-VTF (GT-VAD) 
& GT-VAD transformer query 
& 0.74 $\pm$ 0.12 \\
GT Emotion Prompt 
& paired target audio as oracle prompt 
& 1.00 \\
\bottomrule
\end{tabular}
}
\end{table}

\subsection{Generated Speech Quality}
Table~\ref{tab:generation_obj} evaluates downstream generated speech with the same objective metrics. 
Rows using the fixed IndexTTS2 backend form the main fair comparison. 
SpeakerOnly rows test backend inference when no separate emotion cue is provided. 
Cross-system and oracle rows are diagnostic and excluded from fair-method claims. 
For Qwen3-TTS, two duration-outlier generations are excluded from WER and SS because the model reached the 2048-token generation limit and produced audio far longer than the target utterances.

\begin{table}[t]
\centering
\caption{
Generation-level objective evaluation. 
Fair-input rows use target text \(\mathbf{B}\) and available speaker prompt \(\mathbf{A}\). 
Gen-CoS compares generated speech with the paired target audio in the frozen IndexTTS2 emotion-embedding space.
}
\label{tab:generation_obj}
\fontsize{7.5pt}{9pt}\selectfont
\setlength{\tabcolsep}{2.5pt}
\resizebox{\columnwidth}{!}{%
\begin{tabular}{l|ccc}
\toprule
Condition & Gen-CoS$\uparrow$ & SS$\uparrow$ & WER (\%)$\downarrow$ \\
\midrule
\multicolumn{4}{c}{\emph{Speaker-only and random baselines}} \\
\midrule
IndexTTS2-SpeakerOnly & 0.64 $\pm$ 0.20 & \textbf{0.96 $\pm$ 0.03} & 4.56 \\
Qwen3-TTS-SpeakerOnly & 0.65 $\pm$ 0.18 & 0.94 $\pm$ 0.07 & \textbf{3.85} \\
FishAudio2-SpeakerOnly & 0.64 $\pm$ 0.17 & 0.94 $\pm$ 0.04 & 4.00 \\
Random Prompt + IndexTTS2 & 0.54 $\pm$ 0.18 & 0.91 $\pm$ 0.05 & 4.95 \\
\midrule
\multicolumn{4}{c}{\emph{Explicit VAD baselines}} \\
\midrule
VAD-RET-LLM + IndexTTS2 & 0.55 $\pm$ 0.17 & 0.92 $\pm$ 0.05 & 4.67 \\
VAD-RET-VTF + IndexTTS2 & 0.67 $\pm$ 0.17 & 0.93 $\pm$ 0.05 & 4.84 \\
VAD-DIR-VTF + IndexTTS2 & 0.68 $\pm$ 0.17 & 0.94 $\pm$ 0.05 & 4.45 \\
\midrule
\multicolumn{4}{c}{\emph{Main label-free systems}} \\
\midrule
L0-RET-FFN + IndexTTS2 & 0.58 $\pm$ 0.17 & 0.92 $\pm$ 0.05 & 4.95 \\
L0-RET-TTF + IndexTTS2 & 0.75 $\pm$ 0.15 & 0.94 $\pm$ 0.05 & 4.81 \\
L0-DIR-TTF + IndexTTS2 & \textbf{0.77 $\pm$ 0.14} & 0.94 $\pm$ 0.04 & 4.35 \\
\midrule
\multicolumn{4}{c}{\emph{Cross-system diagnostic}} \\
\midrule
EmoSphere++ with LLM-VAD & 0.31 $\pm$ 0.11 & 0.87 $\pm$ 0.05 & 4.74 \\
\midrule
\multicolumn{4}{c}{\emph{Oracle diagnostics}} \\
\midrule
VAD-RET-LLM (GT-VAD) + IndexTTS2 & 0.59 $\pm$ 0.15 & 0.91 $\pm$ 0.05 & 4.63 \\
VAD-RET-VTF (GT-VAD) + IndexTTS2 & 0.71 $\pm$ 0.14 & 0.94 $\pm$ 0.04 & 5.05 \\
VAD-DIR-VTF (GT-VAD) + IndexTTS2 & 0.74 $\pm$ 0.14 & 0.94 $\pm$ 0.04 & 5.16 \\
GT Emotion Prompt + IndexTTS2 & 0.84 $\pm$ 0.08 & 0.94 $\pm$ 0.05 & 5.09 \\
\bottomrule
\end{tabular}
}
\end{table}

\subsection{Subjective Evaluation}
Table~\ref{tab:retrieval_mos} reports mean MOS $\pm$ 95\% confidence intervals computed over 100 pooled ratings per condition (20 listeners $\times$ five target examples), using paired GT audio as the emotion reference.

\begin{table}[t]
\centering
\caption{Subjective emotion-match evaluation using paired GT audio as the emotional reference. R-MOS rates retrieved prompts; G-MOS rates generated speech.}
\label{tab:retrieval_mos}
\fontsize{8pt}{9.5pt}\selectfont
\renewcommand{\pmci}[1]{{\fontsize{7pt}{8pt}\selectfont\,\(\pm\) #1}}
\setlength{\tabcolsep}{3pt}
\begin{tabular}{p{0.58\linewidth}|c|c}
\toprule
Condition & R-MOS$\uparrow$ & G-MOS$\uparrow$ \\
\midrule
\multicolumn{3}{c}{\emph{Speaker-only and random baselines}} \\
\midrule
IndexTTS2-SpeakerOnly & -- & 2.90 \pmci{0.22} \\
Qwen3-TTS-SpeakerOnly & -- & 2.75 \pmci{0.20} \\
FishAudio2-SpeakerOnly & -- & 2.27 \pmci{0.22} \\
Random Prompt + IndexTTS2 & 2.77 \pmci{0.27} & 2.86 \pmci{0.25} \\
\midrule
\multicolumn{3}{c}{\emph{Explicit VAD baselines}} \\
\midrule
VAD-RET-LLM + IndexTTS2 & 2.51 \pmci{0.25} & 2.13 \pmci{0.21} \\
VAD-RET-VTF + IndexTTS2 & 3.08 \pmci{0.26} & 2.56 \pmci{0.22} \\
VAD-DIR-VTF + IndexTTS2 & -- & 2.73 \pmci{0.19} \\
\midrule
\multicolumn{3}{c}{\emph{Main label-free variants}} \\
\midrule
L0-RET-FFN + IndexTTS2 & 3.05 \pmci{0.25} & 3.14 \pmci{0.26} \\
L0-RET-TTF + IndexTTS2 & \textbf{3.71 \pmci{0.24}} & 3.42 \pmci{0.23} \\
L0-DIR-TTF + IndexTTS2 & -- & \textbf{3.43 \pmci{0.23}} \\
\midrule
\multicolumn{3}{c}{\emph{Oracle cue upper bound}} \\
\midrule
GT Emotion Prompt + IndexTTS2 & -- & 3.67 \pmci{0.22} \\
\bottomrule
\end{tabular}
\end{table}

\subsection{Runtime Profile}
Table~\ref{tab:resource_profile} reports warm one-query runtime on an NVIDIA H100 NVL GPU.
Each value is averaged over three timed runs after one warmup run and omits model loading time.
RET rows stop at top-1 prompt selection, while DIR and generation rows include waveform synthesis.
LLM-VAD rows use cached predictions and therefore exclude remote LLM latency.
Peak memory is sampled with \texttt{nvidia-smi}.

\begin{table}[t]
\centering
\caption{Warm runtime profile.}
\label{tab:resource_profile}
\scriptsize
\setlength{\tabcolsep}{2.5pt}
\resizebox{\columnwidth}{!}{%
\begin{tabular}{lllrr}
\toprule
Method & Stage & Module / backend & Time (s) & Peak mem. (GB) \\
\midrule
Speaker-only & Generation & IndexTTS2 & 4.73 & 16.59 \\
Speaker-only & Generation & Qwen3-TTS & 6.65 & 3.60 \\
Speaker-only & Generation & FishAudio2 & 30.22 & 20.81 \\
Emotion + speaker & Generation & IndexTTS2 & 5.40 & 17.04 \\
VAD-RET-LLM & Retrieval & CPU & 0.003 & 0.00 \\
VAD-RET-VTF & Retrieval & VTF \(h_\psi\) & 0.047 & 14.43 \\
VAD-DIR-VTF & Direct gen. & IndexTTS2 & 4.40 & 17.04 \\
L0-RET-FFN & Retrieval & FFN \(f_\theta\) & 0.025 & 3.22 \\
L0-RET-TTF & Retrieval & TTF \(g_\phi\) & 0.054 & 14.43 \\
L0-DIR-TTF & Direct gen. & IndexTTS2 & 4.96 & 17.59 \\
\bottomrule
\end{tabular}
}
\end{table}

\subsection{Discussion}
L0-DIR-TTF and L0-RET-TTF are the strongest systems. L0-DIR-TTF reaches 0.77 Gen-CoS and 3.43 G-MOS, while L0-RET-TTF reaches 0.75 Gen-CoS, 0.81 Prompt-CoS, and 3.42 G-MOS. SpeakerOnly baselines also perform well: IndexTTS2-SpeakerOnly obtains 0.64 Gen-CoS and 2.90 G-MOS, exceeding the automatic VAD-RET-LLM baseline (0.55 Gen-CoS and 2.13 G-MOS). This suggests that modern TTS backends already infer affective delivery reasonably well from text. Inaccurate automatic VAD predictions can then steer prompt selection away from the desired emotion. However, SpeakerOnly remains below GT-VAD transformer oracles (0.71--0.74 Gen-CoS), showing that explicit emotion conditions can help when the target VAD is known. The GT-VAD Transformer oracles also score below the label-free Transformers in Gen-CoS, suggesting that VAD alone may not capture all emotion-relevant information represented in the backend embedding space.

These results place expressive TTS control into three levels. The first relies on manual cue selection, the second predicts explicit emotion labels or VAD values, and the third predicts cues directly in the TTS emotion-embedding space. EmoPilot implements the third, removing the explicit affect-label bottleneck while retaining an inspectable, replaceable cue. It improves expressive generation over SpeakerOnly and automatic cue selection over symbolic prediction.

Direct latent conditioning matches or slightly outperforms retrieval in emotional match for the label-free and VAD-conditioned Transformers (Tables~\ref{tab:generation_obj} and~\ref{tab:retrieval_mos}). The GT-VAD oracle comparison in Table~\ref{tab:generation_obj} shows a similar trend. This suggests that even a large retrieval pool may lack prompts matching the intended emotional realization, limiting retrieval quality through its emotional coverage.

Two representative failure cases illustrate ambiguity in text-to-emotion prediction: one target recording carries much stronger sadness than its transcript suggests; another sounds flatter and more like detached narration although its text appears fear-related. A sentence can support multiple valid emotional deliveries, so selecting the intended cue may require broader dialogue context.

\section{Conclusion}
We propose \emph{EmoPilot}, a label-free framework that predicts TTS emotion embeddings from standard zero-shot inputs, without explicit emotion labels, VAD values, natural-language affect descriptions, or target audio at fair inference. Its predictions support retrieval or direct conditioning, reducing per-utterance manual cue selection for long-form TTS. On MSP-Podcast with IndexTTS2, the Text-Prompt Transformers outperform explicit VAD baselines in prompt similarity and generated-speech emotional match, approaching the GT emotion-prompt upper bound without modifying the synthesizer. The predictors are trained against the IndexTTS2 emotion encoder and require a compatible conditioning interface; extension to other backends remains future work.

\bibliographystyle{IEEEtran}
\bibliography{mybib}

% Generated by IEEEtran.bst, version: 1.13 (2008/09/30)
\begin{thebibliography}{10}
\providecommand{\url}[1]{#1}
\csname url@samestyle\endcsname
\providecommand{\newblock}{\relax}
\providecommand{\bibinfo}[2]{#2}
\providecommand{\BIBentrySTDinterwordspacing}{\spaceskip=0pt\relax}
\providecommand{\BIBentryALTinterwordstretchfactor}{4}
\providecommand{\BIBentryALTinterwordspacing}{\spaceskip=\fontdimen2\font plus
\BIBentryALTinterwordstretchfactor\fontdimen3\font minus
  \fontdimen4\font\relax}
\providecommand{\BIBforeignlanguage}[2]{{%
\expandafter\ifx\csname l@#1\endcsname\relax
\typeout{** WARNING: IEEEtran.bst: No hyphenation pattern has been}%
\typeout{** loaded for the language `#1'. Using the pattern for}%
\typeout{** the default language instead.}%
\else
\language=\csname l@#1\endcsname
\fi
#2}}
\providecommand{\BIBdecl}{\relax}
\BIBdecl

\bibitem{casanova2024xtts}
\BIBentryALTinterwordspacing
E.~Casanova, K.~Davis, E.~Gölge, G.~Göknar, I.~Gulea, L.~Hart, A.~Aljafari,
  J.~Meyer, R.~Morais, S.~Olayemi, and J.~Weber, ``Xtts: a massively
  multilingual zero-shot text-to-speech model,'' 2024. [Online]. Available:
  \url{https://arxiv.org/abs/2406.04904}
\BIBentrySTDinterwordspacing

\bibitem{chen2025f5tts}
\BIBentryALTinterwordspacing
Y.~Chen, Z.~Niu, Z.~Ma, K.~Deng, C.~Wang, J.~Zhao, K.~Yu, and X.~Chen,
  ``F5-tts: A fairytaler that fakes fluent and faithful speech with flow
  matching,'' 2025. [Online]. Available: \url{https://arxiv.org/abs/2410.06885}
\BIBentrySTDinterwordspacing

\bibitem{du2025cosyvoice3}
\BIBentryALTinterwordspacing
Z.~Du, C.~Gao, Y.~Wang, F.~Yu, T.~Zhao, H.~Wang, X.~Lv, H.~Wang, C.~Ni, X.~Shi,
  K.~An, G.~Yang, Y.~Li, Y.~Chen, Z.~Gao, Q.~Chen, Y.~Gu, M.~Chen, Y.~Chen,
  S.~Zhang, W.~Wang, and J.~Ye, ``Cosyvoice 3: Towards in-the-wild speech
  generation via scaling-up and post-training,'' 2025. [Online]. Available:
  \url{https://arxiv.org/abs/2505.17589}
\BIBentrySTDinterwordspacing

\bibitem{deng2025indextts}
\BIBentryALTinterwordspacing
W.~Deng, S.~Zhou, J.~Shu, J.~Wang, and L.~Wang, ``Indextts: An industrial-level
  controllable and efficient zero-shot text-to-speech system,'' 2025. [Online].
  Available: \url{https://arxiv.org/abs/2502.05512}
\BIBentrySTDinterwordspacing

\bibitem{liao2024fishspeech}
\BIBentryALTinterwordspacing
S.~Liao, Y.~Wang, T.~Li, Y.~Cheng, R.~Zhang, R.~Zhou, and Y.~Xing,
  ``Fish-speech: Leveraging large language models for advanced multilingual
  text-to-speech synthesis,'' 2024. [Online]. Available:
  \url{https://arxiv.org/abs/2411.01156}
\BIBentrySTDinterwordspacing

\bibitem{Qwen3-TTS}
\BIBentryALTinterwordspacing
H.~Hu, X.~Zhu, T.~He, D.~Guo, B.~Zhang, X.~Wang, Z.~Guo, Z.~Jiang, H.~Hao,
  Z.~Guo, X.~Zhang, P.~Zhang, B.~Yang, J.~Xu, J.~Zhou, and J.~Lin, ``Qwen3-tts
  technical report,'' \emph{arXiv preprint arXiv:2601.15621}, 2026. [Online].
  Available: \url{https://arxiv.org/abs/2601.15621}
\BIBentrySTDinterwordspacing

\bibitem{xue2024RAG}
\BIBentryALTinterwordspacing
J.~Xue, Y.~Deng, Y.~Gao, and Y.~Li, ``Retrieval augmented generation in
  prompt-based text-to-speech synthesis with context-aware contrastive
  language-audio pretraining,'' 2024. [Online]. Available:
  \url{https://arxiv.org/abs/2406.03714}
\BIBentrySTDinterwordspacing

\bibitem{zhou2025indextts2}
\BIBentryALTinterwordspacing
S.~Zhou, Y.~Zhou, Y.~He, X.~Zhou, J.~Wang, W.~Deng, and J.~Shu, ``Indextts2: A
  breakthrough in emotionally expressive and duration-controlled
  auto-regressive zero-shot text-to-speech,'' 2025. [Online]. Available:
  \url{https://arxiv.org/abs/2506.21619}
\BIBentrySTDinterwordspacing

\bibitem{li2026emorltts}
\BIBentryALTinterwordspacing
H.~Li, Y.~Liu, Y.~Sun, H.~Shi, L.~Qu, and T.~Li, ``Emorl-tts: Reinforcement
  learning for fine-grained emotion control in llm-based tts,'' 2025. [Online].
  Available: \url{https://arxiv.org/abs/2510.05758}
\BIBentrySTDinterwordspacing

\bibitem{wu2024laughlater}
\BIBentryALTinterwordspacing
H.~Wu, X.~Wang, S.~E. Eskimez, M.~Thakker, D.~Tompkins, C.-H. Tsai, C.~Li,
  Z.~Xiao, S.~Zhao, J.~Li, and N.~Kanda, ``Laugh now cry later: Controlling
  time-varying emotional states of flow-matching-based zero-shot
  text-to-speech,'' 2024. [Online]. Available:
  \url{https://arxiv.org/abs/2407.12229}
\BIBentrySTDinterwordspacing

\bibitem{zhou2024padcontrol}
\BIBentryALTinterwordspacing
K.~Zhou, Y.~Zhang, S.~Zhao, H.~Wang, Z.~Pan, D.~Ng, C.~Zhang, C.~Ni, Y.~Ma,
  T.~H. Nguyen, J.~Q. Yip, and B.~Ma, ``Emotional dimension control in language
  model-based text-to-speech: Spanning a broad spectrum of human emotions,''
  2024. [Online]. Available: \url{https://arxiv.org/abs/2409.16681}
\BIBentrySTDinterwordspacing

\bibitem{cho2024emospherepp}
\BIBentryALTinterwordspacing
D.-H. Cho, H.-S. Oh, S.-B. Kim, and S.-W. Lee, ``Emosphere++:
  Emotion-controllable zero-shot text-to-speech via emotion-adaptive spherical
  vector,'' 2024. [Online]. Available: \url{https://arxiv.org/abs/2411.02625}
\BIBentrySTDinterwordspacing

\bibitem{liang2025ecetts}
S.~Liang, R.~Zhou, and Q.~Yuan, ``Ece-tts: A zero-shot emotion text-to-speech
  model with simplified and precise control,'' \emph{Applied Sciences},
  vol.~15, no.~9, p. 5108, 2025.

\bibitem{yang2025emovoice}
\BIBentryALTinterwordspacing
G.~Yang, C.~Yang, Q.~Chen, Z.~Ma, W.~Chen, W.~Wang, T.~Wang, Y.~Yang, Z.~Niu,
  W.~Liu, F.~Yu, Z.~Du, Z.~Gao, S.~Zhang, and X.~Chen, ``{EmoVoice}:
  {LLM}-based emotional text-to-speech model with freestyle text prompting,''
  2025, accepted at ACM MM 2025. [Online]. Available:
  \url{https://arxiv.org/abs/2504.12867}
\BIBentrySTDinterwordspacing

\bibitem{chen2024emoknob}
\BIBentryALTinterwordspacing
H.~Chen, R.~Chen, and J.~Hirschberg, ``Emoknob: Enhance voice cloning with
  fine-grained emotion control,'' 2024. [Online]. Available:
  \url{https://arxiv.org/abs/2410.00316}
\BIBentrySTDinterwordspacing

\bibitem{cheng2025umetts}
\BIBentryALTinterwordspacing
Z.-Q. Cheng, X.~Li, J.-Y. He, J.~Chen, X.~Fan, X.~Peng, and A.~G. Hauptmann,
  ``{UMETTS}: A unified framework for emotional text-to-speech synthesis with
  multimodal prompts,'' 2025, accepted at ICASSP 2025. [Online]. Available:
  \url{https://arxiv.org/abs/2404.18398}
\BIBentrySTDinterwordspacing

\bibitem{cha2025jelly}
\BIBentryALTinterwordspacing
J.-H. Cha, S.-B. Kim, H.-S. Oh, and S.-W. Lee, ``Jelly: Joint emotion
  recognition and context reasoning with llms for conversational speech
  synthesis,'' 2025. [Online]. Available:
  \url{https://arxiv.org/abs/2501.04904}
\BIBentrySTDinterwordspacing

\bibitem{liu2025uddetts}
\BIBentryALTinterwordspacing
J.~Liu, Y.~Xiang, H.~Zhao, X.~Li, Y.~Gao, S.~Zhang, and Z.~Ling, ``{UDDETTS}:
  Unifying discrete and dimensional emotions for controllable emotional
  text-to-speech,'' 2025. [Online]. Available:
  \url{https://arxiv.org/abs/2505.10599}
\BIBentrySTDinterwordspacing

\bibitem{liu2025vadcodebook}
Y.~Liu and J.~Yang, ``Emotional speech synthesis based on
  valence-arousal-dominance model and multi-feature codebook,'' in \emph{2025
  International Conference on Asian Language Processing (IALP)}, 2025, pp.
  255--259.

\bibitem{jing2024paraevits}
\BIBentryALTinterwordspacing
X.~Jing, K.~Zhou, A.~Triantafyllopoulos, and B.~W. Schuller, ``Enhancing
  emotional text-to-speech controllability with natural language guidance
  through contrastive learning and diffusion models,'' 2024. [Online].
  Available: \url{https://arxiv.org/abs/2409.06451}
\BIBentrySTDinterwordspacing

\bibitem{wang2025emofilm}
\BIBentryALTinterwordspacing
S.~Wang, A.~Chen, and T.~Zhao, ``Beyond global emotion: Fine-grained emotional
  speech synthesis with dynamic word-level modulation,'' 2025. [Online].
  Available: \url{https://arxiv.org/abs/2509.20378}
\BIBentrySTDinterwordspacing

\bibitem{liang2026tedtts}
\BIBentryALTinterwordspacing
Q.~Liang, Y.~Liu, R.~Wei, N.~Lu, J.~Zhao, and Y.~Wang, ``{TED-TTS}:
  Training-free intra-utterance emotion and duration control for text-to-speech
  synthesis,'' 2026. [Online]. Available:
  \url{https://arxiv.org/abs/2601.03170}
\BIBentrySTDinterwordspacing

\bibitem{xemorag}
\BIBentryALTinterwordspacing
T.~Zuo, J.~Hu, Y.~Li, X.~Zhu, H.~Li, Y.~Yan, J.~Liu, D.~Xie, and L.~Xie,
  ``Xemorag: Cross-lingual emotion transfer with controllable intensity using
  retrieval-augmented generation,'' 2025. [Online]. Available:
  \url{https://arxiv.org/abs/2508.07302}
\BIBentrySTDinterwordspacing

\bibitem{luo2025autostyletts}
\BIBentryALTinterwordspacing
D.~Luo, C.~Ma, W.~Li, J.~Wang, W.~Chen, and Z.~Wu, ``{AutoStyle-TTS}:
  Retrieval-augmented generation based automatic style matching text-to-speech
  synthesis,'' \emph{arXiv preprint arXiv:2504.10309}, 2025. [Online].
  Available: \url{https://arxiv.org/abs/2504.10309}
\BIBentrySTDinterwordspacing

\bibitem{qwen3embedding}
Y.~Zhang, M.~Li, D.~Long, X.~Zhang, H.~Lin, B.~Yang, P.~Xie, A.~Yang, D.~Liu,
  J.~Lin, F.~Huang, and J.~Zhou, ``Qwen3 embedding: Advancing text embedding
  and reranking through foundation models,'' \emph{arXiv preprint
  arXiv:2506.05176}, 2025.

\bibitem{oord2019InfoNCE}
\BIBentryALTinterwordspacing
A.~van~den Oord, Y.~Li, and O.~Vinyals, ``Representation learning with
  contrastive predictive coding,'' 2019. [Online]. Available:
  \url{https://arxiv.org/abs/1807.03748}
\BIBentrySTDinterwordspacing

\bibitem{mahalanobis1936generalized}
P.~C. Mahalanobis, ``On the generalized distance in statistics,''
  \emph{Proceedings of the National Institute of Sciences of India}, vol.~2,
  no.~1, pp. 49--55, 1936.

\bibitem{busso2025msp}
\BIBentryALTinterwordspacing
C.~Busso, R.~Lotfian, K.~Sridhar, W.-C. Lin, L.~Goncalves, A.~R. Naini,
  L.~Martinez-Lucas, H.-C. Chou, and P.~Mote, ``{MSP-Podcast Corpus},'' 2025.
  [Online]. Available: \url{https://arxiv.org/abs/2509.09791}
\BIBentrySTDinterwordspacing

\bibitem{chen2022wavlm}
S.~Chen, C.~Wang, Z.~Chen, Y.~Wu, S.~Liu, Z.~Chen, J.~Li, N.~Kanda,
  T.~Yoshioka, X.~Xiao, J.~Wu, L.~Zhou, S.~Ren, Y.~Qian, Y.~Qian, J.~Wu,
  M.~Zeng, X.~Yu, and F.~Wei, ``Wavlm: Large-scale self-supervised pre-training
  for full stack speech processing,'' \emph{IEEE Journal of Selected Topics in
  Signal Processing}, vol.~16, no.~6, pp. 1505--1518, 2022.

\bibitem{radford2023robust}
\BIBentryALTinterwordspacing
A.~Radford, J.~W. Kim, T.~Xu, G.~Brockman, C.~McLeavey, and I.~Sutskever,
  ``Robust speech recognition via large-scale weak supervision,'' in
  \emph{Proceedings of the 40th International Conference on Machine Learning},
  ser. Proceedings of Machine Learning Research, vol. 202.\hskip 1em plus 0.5em
  minus 0.4em\relax PMLR, 2023, pp. 28\,492--28\,518. [Online]. Available:
  \url{https://proceedings.mlr.press/v202/radford23a.html}
\BIBentrySTDinterwordspacing

\bibitem{ma2024emotion2vec}
Z.~Ma, Z.~Zheng, J.~Ye, J.~Li, Z.~Gao, S.~Zhang, and X.~Chen, ``{emotion2vec}:
  Self-supervised pre-training for speech emotion representation,'' in
  \emph{Findings of the Association for Computational Linguistics: ACL
  2024}.\hskip 1em plus 0.5em minus 0.4em\relax Association for Computational
  Linguistics, 2024, pp. 15\,747--15\,760.

\end{thebibliography}

\end{document}